\documentclass[conference,a4paper]{IEEEtran}

\usepackage{amsmath,amssymb,amsfonts}
\usepackage{graphicx}
\usepackage{cite}
\usepackage{bm}
\usepackage{comment}

\usepackage{color}
\usepackage{soul}

\usepackage[caption=false,font=footnotesize]{subfig}

\title{Computationally Efficient Human Blockage Model for High Frequency Bands}

\author{
\IEEEauthorblockN{Lutfi Samara$^*$, Carla Reinhardt$^\dagger$, Mate Boban$^*$, Thomas Kürner$^\dagger$}
\IEEEauthorblockA{$^*$Heisenberg Research Center, Huawei Technologies Duesseldorf GmbH, Munich, Germany \\
$^\dagger$Technische Universit\"at Braunschweig, Institute for Communications Technology, Braunschweig, Germany}
}

\begin{document}

\cleardoublepage

\maketitle

\begin{abstract}
This paper investigates human blockage modeling in high-frequency wireless systems. In the frequency ranges starting at millimeter waves, the received signal is highly dependent on the finer details of the blocker, such as physical geometry and clothing material; consequently, this leads to rapid fluctuations in the received signal strength. To characterize this behaviour, we derive a human blockage loss range based on the upper and lower envelopes of the blockage loss function.
Following this derivation, we propose a simplified stochastic human blockage model based on strategically sampling the well-known mmMAGIC model to construct upper and lower envelopes. Our analysis demonstrates that this envelope-based approach, combined with Gaussian sampling, captures the essential shadowing dynamics while significantly reducing computational complexity. This model provides a practical framework for simulating realistic human-induced fading in next-generation wireless network deployments.
\end{abstract}
\section{Introduction}

Driven by the demand for unprecedented data rates, wireless systems are shifting toward higher frequency bands to exploit their abundant bandwidth. However, this transition introduces several technological and physical challenges such as severe propagation losses, that complicates data transmission for a fixed antenna dimensionality. At WRC-23, the International Telecommunication Union (ITU) established Resolution 721, officially recognizing frequencies above $275\text{ GHz}$ as vital emerging enablers for future high-capacity networks and advanced scientific research \cite{itu_res721_2023}. Looking ahead to WRC-27, the ITU is considering Agenda Item 1.8, which focuses on technical studies for radiolocation service allocations and sub-millimetric wave imaging systems within the 231.5–700 GHz frequency block \cite{itu_wrc27_ai18}. Given this trend toward adopting higher frequency ranges to provide wireless communication services, it is crucial to carefully model the various characteristics of communications at these high frequencies.

In crowded environments, a critical bottleneck could be human blockage, which causes deep, relatively long-duration fading that can lead to continuous link outages if not properly predicted and addressed. While link/system-level simulators require highly accurate human blockage modeling to ensure reliability, they must also maintain low computational complexity for efficient execution.

\begin{figure}[t!]
    \centering
    \includegraphics[width=0.9\columnwidth]{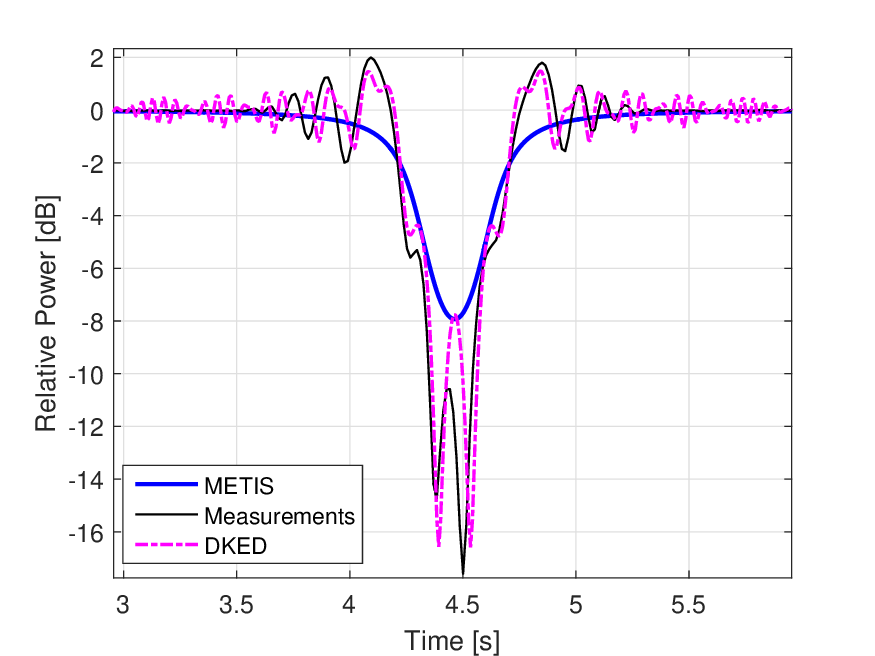} 
    \caption{Measurements vs. DKED and METIS models for human blockage at 9.22~GHz.}
    \label{fig:DKED10}
\end{figure}

Various modeling paradigms exist in the literature. Traditional physical models rely on the Fresnel Kirchhoff diffraction theory, such as the double-knife edge diffraction (DKED) model \cite{jordan1968electromagnetic}. However, evaluating the underlying Fresnel integrals incurs a heavy computational penalty, rendering them impractical for link or system-level simulators. Besides, as the wavelength gets shorter, exactly tracking the measured signals becomes a tedious task, and spending computational resources to do this tracking will not improve the blockage prediction accuracy. Consequently, low-complexity alternatives like the METIS model emerged. The METIS model utilizes a simplified arctangent function to estimate diffraction loss \cite{metis_d14_2015,medbo2004temporal}, but it lacks precision and typically acts only as an upper bound on the actual loss. As an example, at lower frequencies, specifically at around 10 GHz, the Fresnel-integral-based DKED model is capable of reasonably tracking the variations of the received signal. Figure \ref{fig:DKED10} compares the original DKED model \cite{jordan1968electromagnetic}, the METIS model \cite{metis_d14_2015,medbo2004temporal} and the corresponding measurements performed at 9.22 GHz. For the 9.22 GHz measurements, we refer the reader to \cite{11577426} for more details on the measurements campaign. The original DKED model exhibits an oscillatory behaviour with pronounced constructive and destructive interference patterns around the blockage center. These rapid fluctuations originate from the coherent interaction between the diffracted waves generated at the blocker edges, where as depicted in Fig. \ref{fig:DKED10}, such modeled interactions reasonably agree with the measurement results. In contrast, the METIS-based approximation gain produces a much smoother attenuation profile, effectively capturing only the upper envelope of the blockage event while neglecting the interference ripples. In conclusion, for lower frequencies, adopting a complicated diffraction-based model is beneficial in tracking the received signal power. However, as the carrier frequency increases (the wavelength becomes shorter), the ability of such complex diffraction-based models to accurately follow the received signal deteriorates as the propagation characteristics become hypersensitive to e.g. the geometric features of the human blocker and the electromagnetic properties of their clothing, making exact deterministic modeling overly complicated.

To enhance prediction accuracy without applying the Fresnel integral, the mmMAGIC model \cite{peter2017mmmagic} integrates phase information into the loss function, significantly improving tracking within the shadowing region over the METIS model, and is comparable to the DKED model. Nevertheless, although the computational complexity is lower than that of the DKED model due to the absence of the Fresnel integral in the formulation, the efficacy of the mmMAGIC model degrades in terms of predicting the blockage-induced loss at higher frequencies (e.g., the mmWave and sub-THz bands).  

To address these limitations, this paper introduces a computationally efficient, envelope-based human blockage model. By analyzing the upper and lower envelopes of the mmMAGIC model, we identify the spatial coordinates where constructive and destructive combinations of the received signal patterns manifest. We then evaluate the mmMAGIC loss function at these critical positions to bound the fading characteristics. Leveraging these derived envelopes, we propose a stochastic human blockage framework constructed via systematic sampling of the mmMAGIC model, achieving a trade-off between tracking accuracy and simulation complexity.

\section{Proposed Model}


In this section, we specify the approach for constructing the upper and lower envelopes of the loss induced by human blockage at higher frequencies. When these bounds are derived, a range for the human blockage induced loss in the received signal power can be determined. The rationale behind the adoption of such an approach is that it is challenging to track the phase of the received signal due to human blockage when the wavelength is in or below the millimeter range in comparison to the blocker dimensions, which makes tracking of the received power very challenging. Therefore, an upper and lower envelope of the loss functions are derived. To do this, we resort to the mmMAGIC model, an extension of the simplified METIS model that includes the phase of the diffracted signals. While it accounts for the impact of phase variations in the loss function, the model remains more mathematically tractable than other Fresnel-integral-based models; where they require meticulous treatment of the Fresnel integral, which lacks a closed-form solution. 

For further tractability of the derivation, we consider the mmMAGIC human blockage expression in the top projection, i.e.,  only considering the width of the blocker (please refer to Appendix A for more details)

\begin{align}
&L_{\mathrm{mmMAGIC}}(s) =\nonumber\\ &20\log_{10}\left(\left| 1 - \sum_{n=1}^2 g_{2n}\left[ 0.5 - \frac{ph_{2n}}{Ph}F_{2n} \right] \right| \right).\label{eq:reduced_mmMAGIC}
\end{align}

In the blockage region (NLoS), the sign coefficients satisfy $g_{21} = g_{22} = 1$, and the argument inside the log function yields
\begin{equation}\label{eq:eq2}
1 - 
\left[\frac{1}{2} - \frac{ph_{21}(s)}{Ph} F_{21}(s)\right]
-
\left[\frac{1}{2} - \frac{ph_{22}(s)}{Ph} F_{22}(s)\right].
\end{equation}

Rewriting (\ref{eq:eq2}), we obtain
\begin{equation}
 \rho_1 F_{21} + \rho_2 F_{22},
\end{equation}
where
\begin{equation}
\rho_b = \frac{ph_{2b}}{Ph} = e^{-j \frac{2\pi}{\lambda} \Delta_b}, \ \ b\in \{1,2\},
\end{equation}
and $\Delta_1$ and $\Delta_2$ represent the difference between the LoS path length and the length of both the Tx-right edge-Rx and Tx-left edge-Rx, respectively. 

The constructive and destructive combinations of the
two diffracted contributions are governed by their
relative phase. In particular, the squared magnitude
of the received field contribution can be expressed as
\begin{align}
\left|\rho_1F_{21}+\rho_2F_{22}\right|^2
&= F_{21}^2+F_{22}^2 \nonumber\\
&\quad+2F_{21}F_{22}
\cos\left(\frac{2\pi}{\lambda}
(\Delta_2-\Delta_1)\right).
\end{align}

For the destructive combination case, the two
diffracted contributions are out of phase, resulting in
\begin{equation}
\Delta_2-\Delta_1
=q_o\frac{\lambda}{2},
\qquad q_o\in\{1,3,5,\ldots\}.
\end{equation}
Similarly, for the constructive combination case,
the two diffracted contributions are in phase, yielding
\begin{equation}
\Delta_2-\Delta_1
=q_e\frac{\lambda}{2},
\qquad q_e\in\{0,2,4,\ldots\}.
\end{equation}
These conditions characterize the relative-phase
alignment of the two diffracted contributions,
while the resulting received power also depends
on their respective diffraction coefficients.

Let $y$ denote the perpendicular offset of the blocker center from the LOS, and let $w$ denote the blocker width. The two edges are located at
\begin{equation}
h_1 = y + \frac{w}{2}, \quad h_2 = y - \frac{w}{2}.
\end{equation}

The excess path length for an edge can be written as
\begin{align}
    \Delta_b = D1_{2b} + D2_{2b} - r, \ \ b\in\{1,2\}
\end{align}
where
\begin{align}
    D1_{21} &= \sqrt{d_1^2 + h_1^2},\ \ D1_{22} = \sqrt{d_1^2 + h_2^2},\\
    D2_{21} &= \sqrt{d_2^2 + h_1^2},\ \ D2_{22} = \sqrt{d_2^2 + h_2^2}. 
\end{align}
Substituting $h_1$ and $h_2$ in $D1_{21}$, $ D1_{22} $, $D2_{21}$ and $D2_{22}$, which they are inserted into $\Delta_b$, we get the difference between the excess path lengths of the two diffracted contributions. 

Accordingly, the spatial sampling offsets $y_q$ corresponding to the constructive and destructive additions are determined by solving
\begin{equation}
\left|\Delta_1(y_q)-\Delta_2(y_q)\right|
=q_n\frac{\lambda}{2},
\qquad n\in\{o,e\}.
\label{eq:exact_sampling}
\end{equation}
Let $s_c$ denote the center-crossing position, i.e., the position at which the blocker center lies on the LoS link. The offsets $y_q$ derived above are measured relative to this center crossing. Therefore, the corresponding physical sampling locations of the blockage loss function are
\begin{equation}
    s_q = s_c \pm y_q.
\end{equation}
This approach enables sub-sampling of the mmMAGIC model exclusively at the spatial locations where constructive and destructive interference occur, thereby mitigating the computational burden of exhaustively evaluating every point of the model. Based on this formulation, we define the characteristic envelope values as
\begin{align}
    L_u &= \min_y L_{\mathrm{mmMAGIC}}(y_q)\Big|_{q_n=q_e},\\
    L_l &= \min_y L_{\mathrm{mmMAGIC}}(y_q)\Big|_{q_n=q_o},
\end{align}
where $L_u$ and $L_l$ represent the minimum of the upper and lower envelopes. Then, the upper envelope is constructed from the five
characteristic points
\begin{equation}
(s_0,0),\quad (s_1,0),\quad (s_c,L_u),\quad (s_2,0),\quad (s_3,0),
\end{equation}
whereas the lower envelope is constructed from
\begin{equation}
(s_0,0),\quad (s_1,0),\quad (s_c,L_l),\quad (s_2,0),\quad (s_3,0),
\end{equation}
where $s_1$ and $s_2$ are determined as the first and last threshold-crossing positions surrounding the blockage event, respectively, using the condition $L_{\mathrm{mmMAGIC}}(s)<\varepsilon$, where $\varepsilon<0$ is a small negative threshold defining the onset and end of the blockage event. These defined consecutive points are connected by a linear interpolation. 
{The linearly interpolated range was used as it was experimentally shown to  be more robust to geometric imperfections (variation in blocker width/breadth) and to the model simplifications (diffraction over single plain) as compared to the pure envelope of the mmMAGIC model.} Both envelopes remain at 0 dB outside the blockage interval, decrease toward their respective characteristic attenuation levels, and return to 0 dB after the center of the blockage event.

Once the upper and lower envelopes have been constructed, individual blockage-loss realizations are generated statistically. At each spatial point $s_i$, a new random variable is drawn. Both its mean and variance are determined by the upper and lower envelope values at that same spacial position. The mean is defined as
\begin{equation}
\mu_L(s_i)=
\frac{L_u(s_i)+L_l(s_i)}{2}.
\end{equation}

It is clear from the formulation that the stochastic blockage loss is modeled independently at each spatial point. For each sample $s_i$, a standard normal random variable $z_i$ is drawn, and the blockage loss is given by
\begin{equation}
L(s_i)=\mu_L(s_i)+\sigma_L(s_i)z_i,
\end{equation}
where $z_i\sim\mathcal{N}(0,1)$. The variance is explicitly dependent on $s$ and is defined by the instantaneous separation between the upper and lower envelopes, where
\begin{equation}
\sigma_L^2(s_i)=
\left|L_u(s_i)-L_l(s_i)\right|.
\end{equation}

Consequently, $L(s_i)\sim\mathcal{N}(\mu_L(s_i),\sigma_L^2(s_i))$. The variance is zero outside the blockage interval $[s_1,s_2]$  because the upper and lower envelopes both equal 0 dB, and it increases as the two envelopes separate within the blockage event, being largest at the midpoint $s_c$. Thus, the stochastic variability is naturally strongest where the uncertainty in blockage loss is largest.

A summary of the model generation procedure is as follows:
\begin{itemize}
\item Use the derived lower and upper envelopes based on the mmMAGIC model to identify the blockage onset $s_1$ and blockage end $s_2$. 
\item Define the central blockage point $s_c$, as the midpoint of the blockage interval.
\item Compute $L_u$ and $L_l$ as the minimum of the upper and lower envelopes of the mmMAGIC model.
\item Introduce outer unobstructed reference points $s_0$ and $s_3$ and assign them a value of 0 dB.
\item Construct the upper envelope by linearly connecting $(s_0,0),\quad (s_1,0),\quad (s_c,L_u),\quad (s_2,0),\quad (s_3,0)$.
\item Construct the lower envelope in the same manner using $L_l$ at $s_c$.
\item For each position, compute the mean variance and draw a new independent Gaussian sample.
\end{itemize}

It is important to emphasize that the proposed model does not fit its loss function to any specific measured blockage loss, but rather derives it based on the above mentioned procedure.

\section{Results}

\subsection{Measurement Setup}
The measurements for the 300 GHz scenario are taken from the campaign reported in~\cite{Doeker2025HumanMotion}. The campaign employed an m-sequence correlation-based channel sounder with 
a pseudo-random noise sequence of 12th order with 4,095 chips generated using a 9.22 GHz clock. The baseband signal had an approximately 8 GHz bandwidth, with an effective calibrated bandwidth of 4 GHz, and frequency extenders were used to obtain the centre frequency of 304.26 GHz. The measurements were conducted in a meeting room of approximately 6.5 m by 6 m, and the antenna height was at 1.3~meters. The transmitter and receiver were aligned for the line-of-sight blockage measurements. The distance between the Tx and Rx is around 4.7 meters while human blocker moves along perpendicular directions, crossing the line-of-sight link in the middle. The antenna gain was at 14.9 dB with a 30 degrees half-power beam-width. This antenna configuration was measured 10 times per movement direction. Further details of the measurement campaign are provided in \cite{Doeker2025HumanMotion}.

\subsection{Model Verification}

\begin{figure}[t!]
    \centering
    \includegraphics[width=0.9\columnwidth]{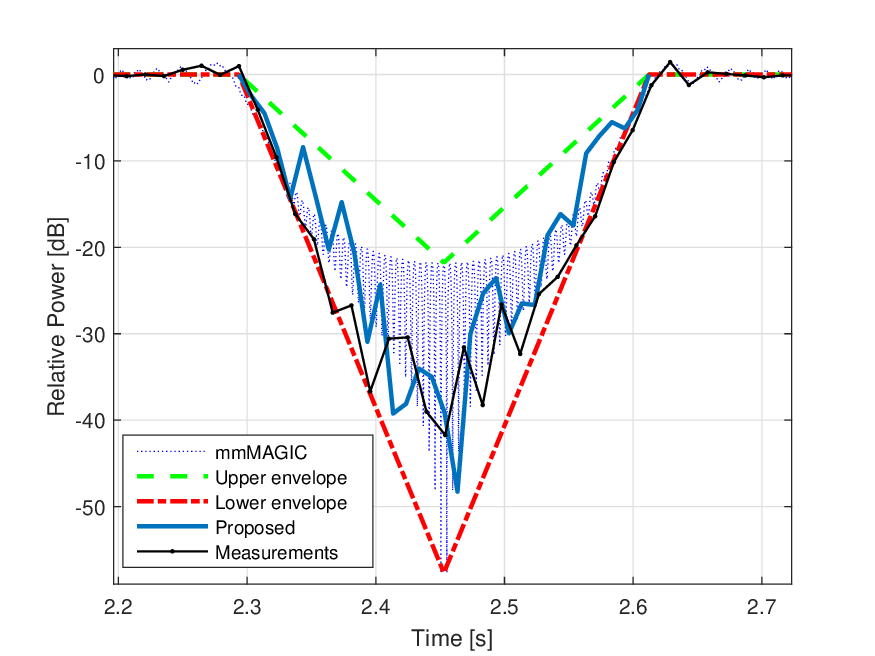} 
    \caption{Measurements, proposed enveloped, proposed model vs. times at 300 GHz.}
    \label{fig:fast64}
\end{figure}

Fig. \ref{fig:fast64} shows a comparison between the mmMAGIC model \cite{peter2017mmmagic} and the measured blockage at 300 GHz. The figure reveals noticeable discrepancies, particularly in the ability of the mmMAGIC model to accurately track the temporal evolution of the attenuation. While the mmMAGIC model captures the overall blockage trend, it struggles to reproduce the finer variations observed in the measurements. In particular, the predicted oscillatory behaviour and the depth of the attenuation do not consistently align with the measured signal fluctuations. This mismatch can be attributed to several factors, including the simplifying assumptions of the model such as idealized blocker geometry, deterministic diffraction mechanisms, and omission of additional propagation effects like over-the-top/shoulder diffraction, scattering, and material-dependent absorption. As discussed, at such high frequencies, these effects/omissions can significantly influence the received power, leading to deviations from the purely diffraction-based prediction. As a result, although the mmMAGIC model provides a useful analytical approximation of blockage behavior, its accuracy in tracking real-world measurements at 300 GHz remains limited, especially in capturing the detailed dynamics of the fading process. The proposed bounds on the other hand contain most of the measurement points for $\varepsilon=-1.5$ dB, and the generated model (Proposed) is able to recreate the attenuation profile of the measurements. Appendix B compares the proposed model against ten independently recorded measurement realizations, demonstrating that the framework successfully captures the empirical fading behavior.

\begin{figure}[t!]
    \centering
    \includegraphics[width=1\columnwidth]{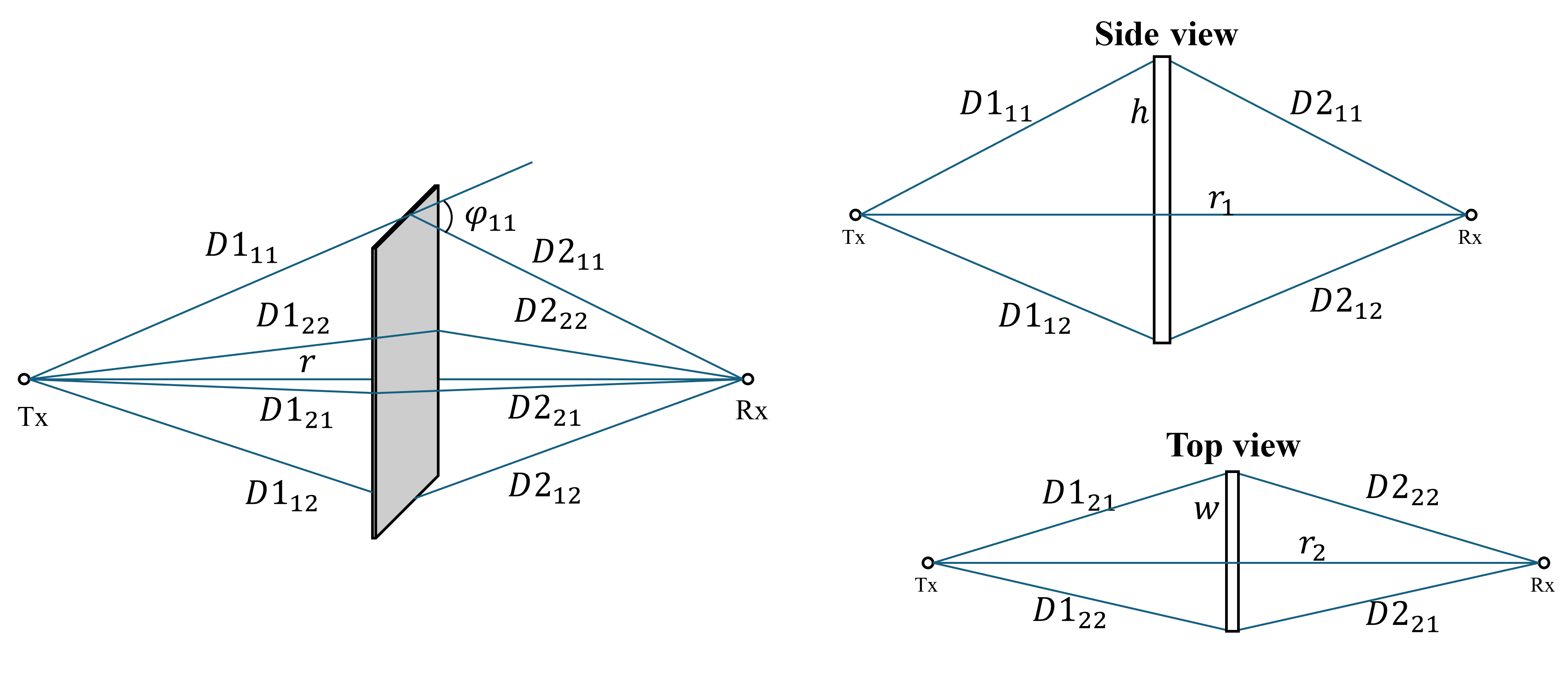} 
    \caption{Reproduction of a schematic drawing of the mmMAGIC model.}
    \label{fig:mmMAGIC}
\end{figure}

\begin{figure*}[!t]
    \centering

    \setkeys{Gin}{
        width=0.18\textwidth,            
        height=0.15\textheight,
        keepaspectratio
    }

    \subfloat{\includegraphics{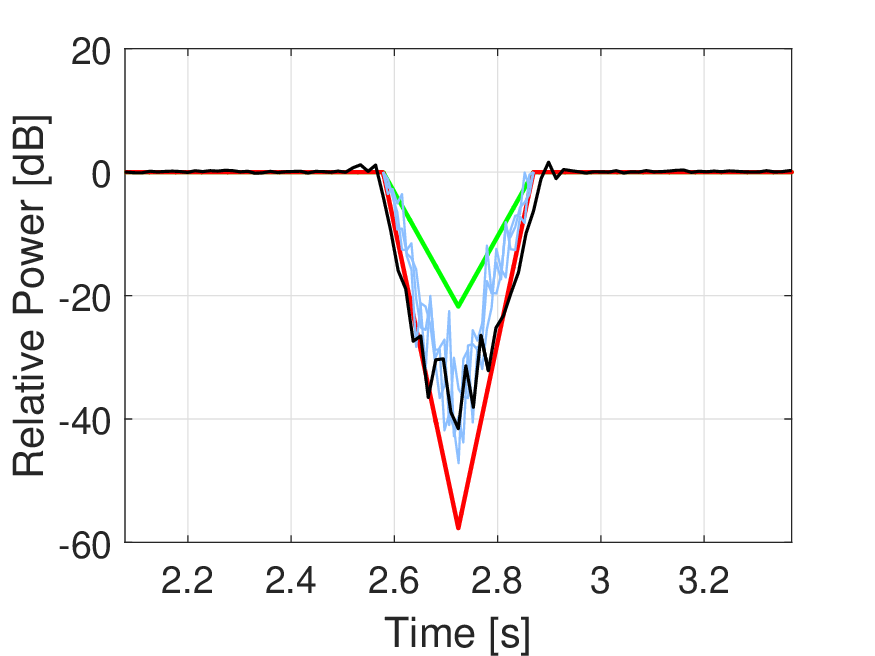}\label{fig:ch1}}\hfill
    \subfloat{\includegraphics{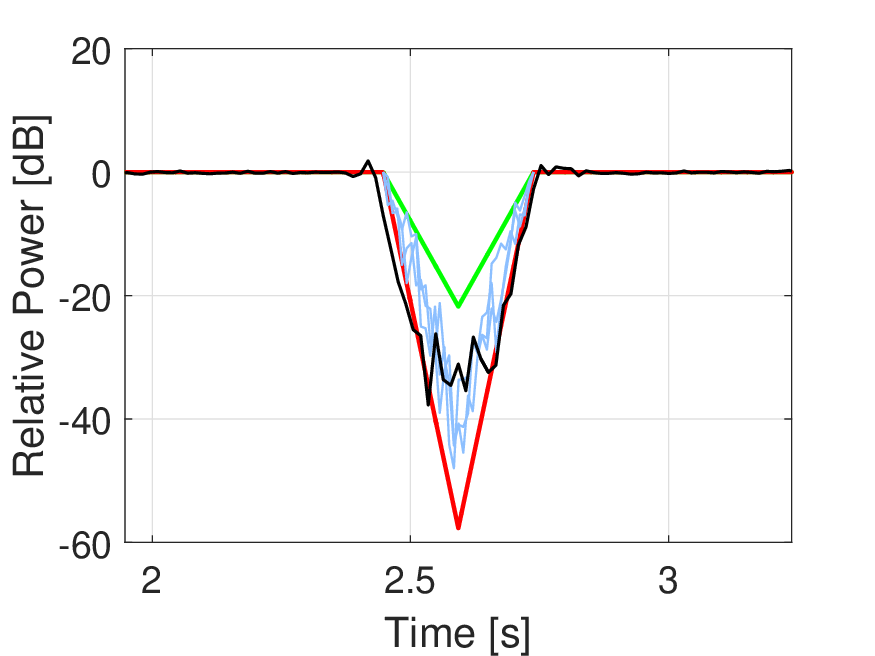}\label{fig:ch2}}\hfill
    \subfloat{\includegraphics{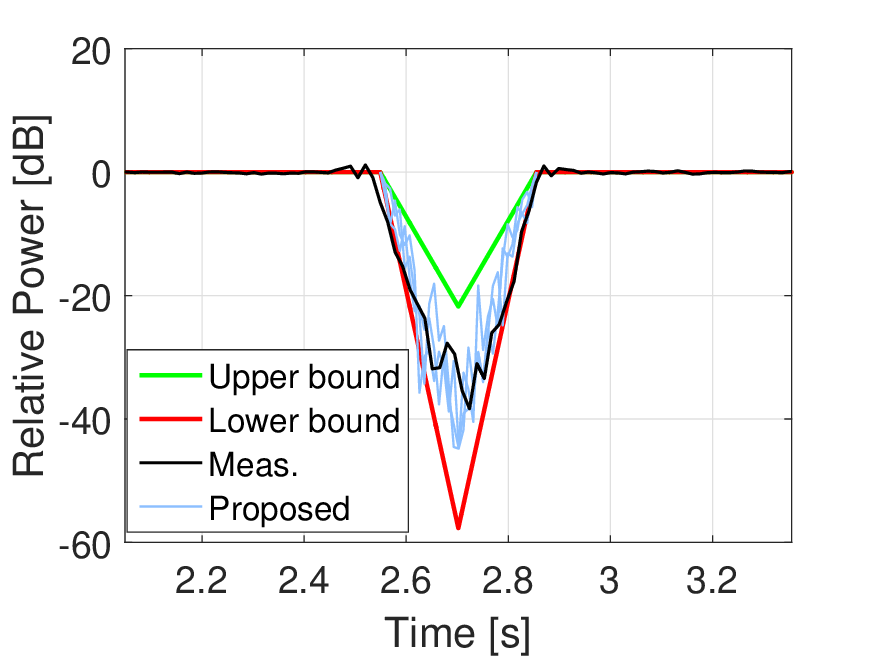}\label{fig:ch3}}\hfill
    \subfloat{\includegraphics{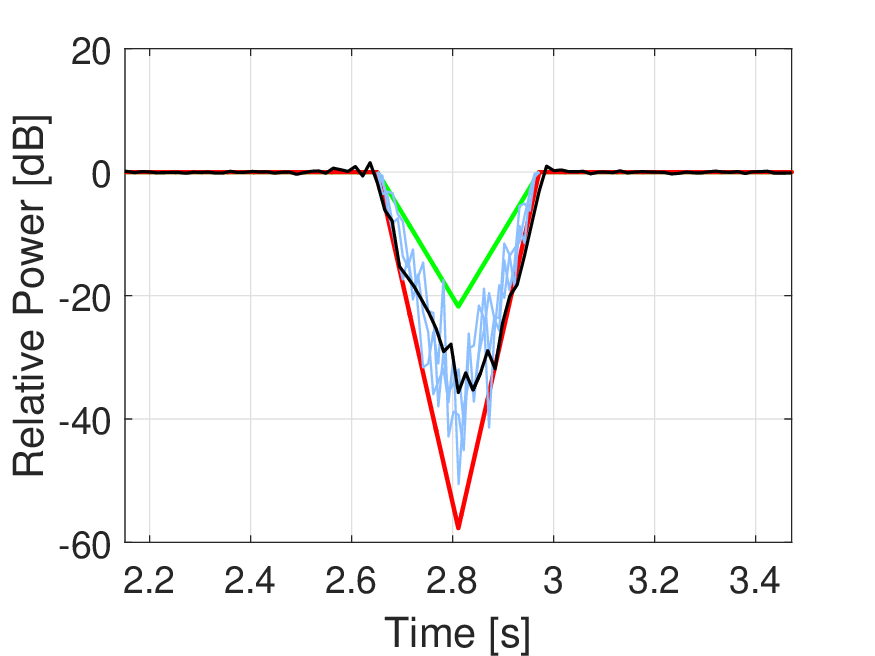}\label{fig:ch4}}\hfill
    \subfloat{\includegraphics{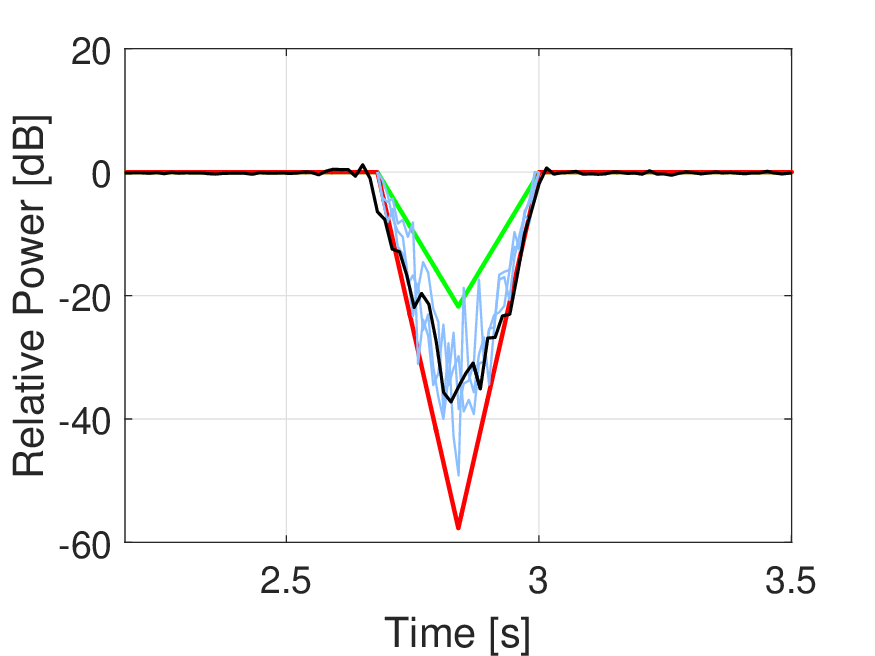}\label{fig:ch5}}

    \subfloat{\includegraphics{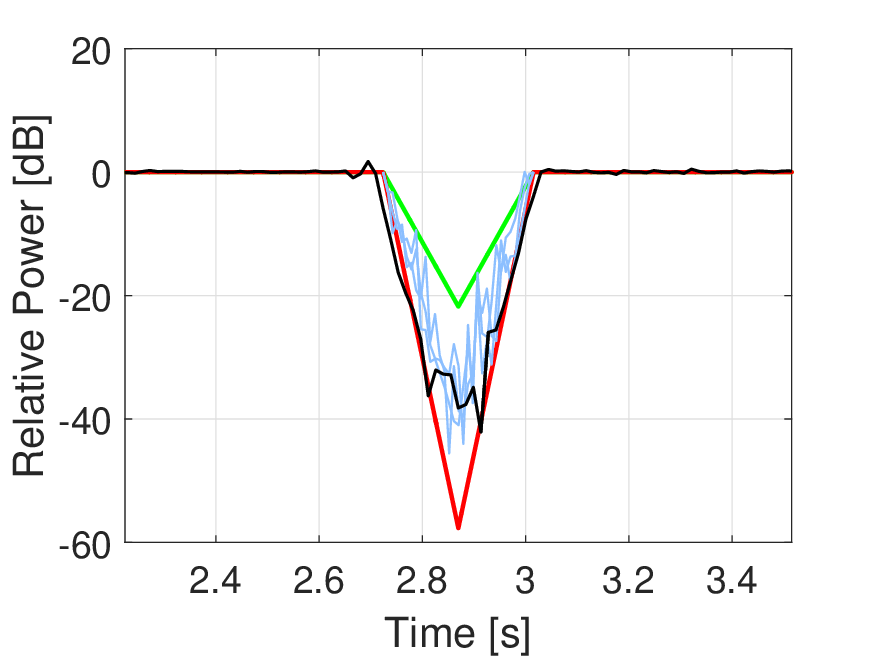}\label{fig:ch6}}\hfill
    \subfloat{\includegraphics{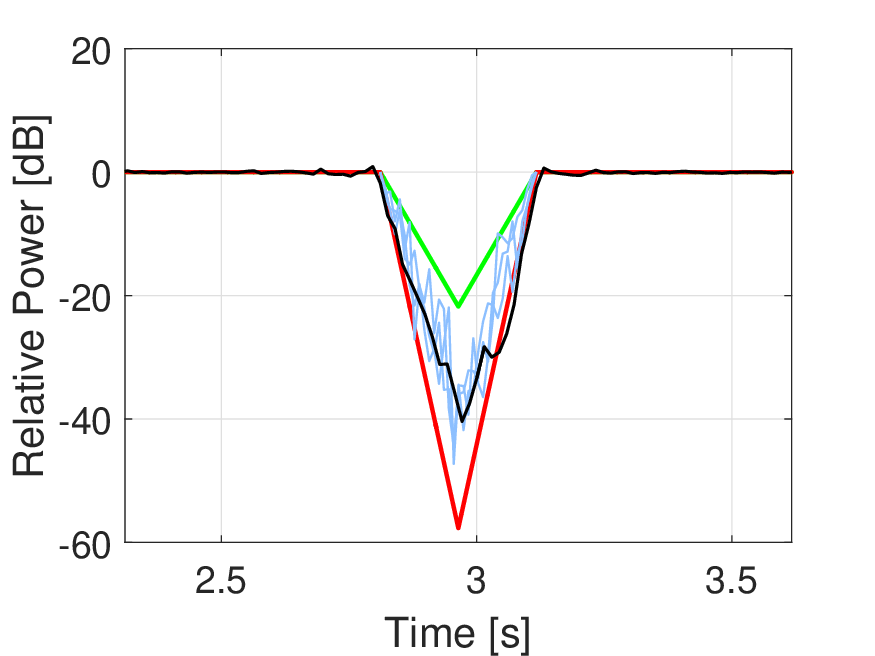}\label{fig:ch7}}\hfill
    \subfloat{\includegraphics{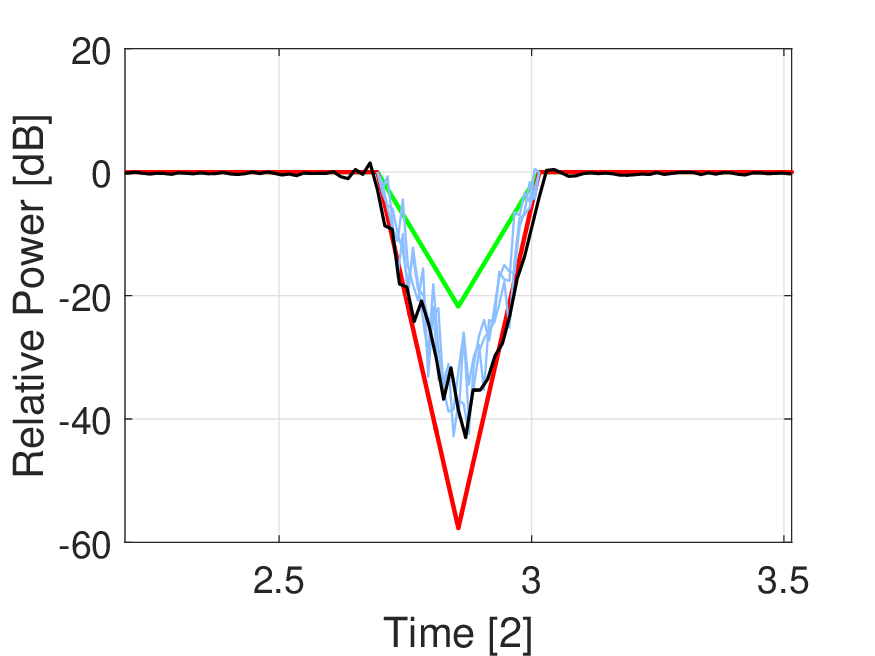}\label{fig:ch8}}\hfill
    \subfloat{\includegraphics{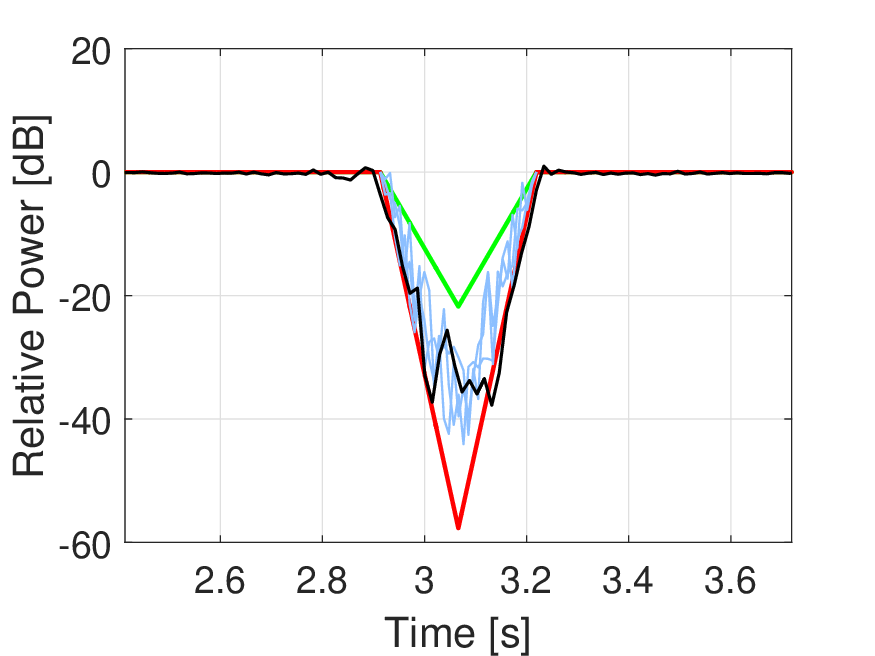}\label{fig:ch9}}\hfill
    \subfloat{\includegraphics{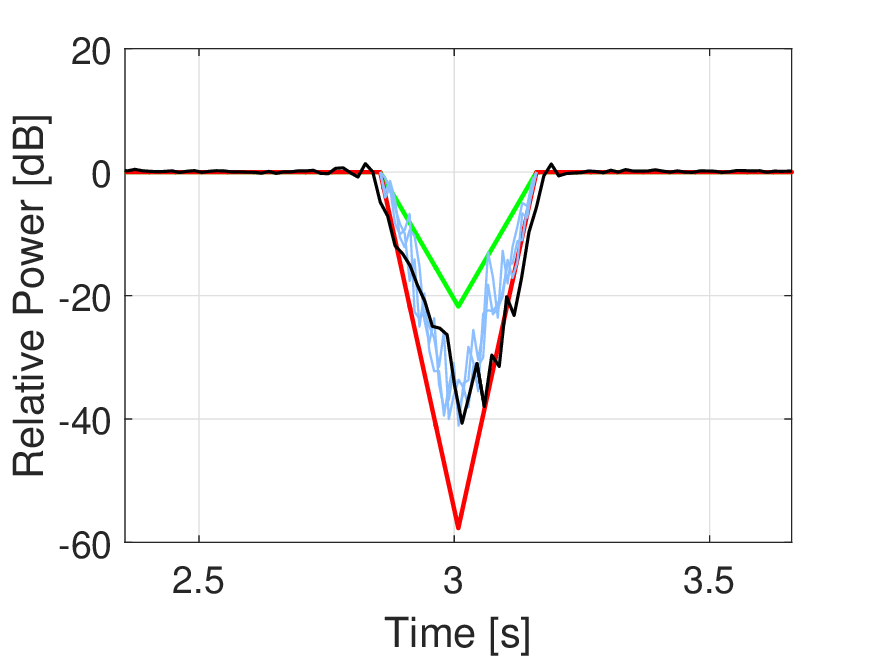}\label{fig:ch10}}

    \caption{Comparison between the proposed model and channel measurements.}
    \label{fig:model_measurements}
\end{figure*}
\section{Conclusion}

This paper introduces a low-complexity, envelope-based human blockage model tailored for simulating blockage in high frequencies. By analyzing the structural characteristics of the well-known mmMAGIC model, we derived the upper and lower envelopes that establish an empirically validated boundary range for blockage-induced attenuation. Leveraging this framework, a simple random human blockage loss function is derived based on the derived envelopes. Our numerical evaluations reveal the following trade-off: while traditional Fresnel-integral based (DKED) diffraction models offer accurate tracking at lower frequencies, their reliance on exact phase synchronization becomes useless as the wavelength becomes shorter. The proposed model bypasses the exact tracking of the diffracted phases by capturing the envelope dynamics directly. The results show that our framework tracks experimental measurement data at higher frequencies while offering a low computational overhead necessary for efficient system evaluations at higher frequencies.

\appendices

\section{mmMAGIC Model}

The mmMAGIC human blockage model \cite{peter2017mmmagic} is an extension of the METIS model in the sense that it improves the loss function performance in the blockage region by incorporating the phase of the diffracted signal. Considering the four sides of a rectangular sheet (unlike (\ref{eq:reduced_mmMAGIC}) which considers the diffracted waves from the horizontal edges only), the loss function may be written as
\begin{align} \nonumber
L_{\mathrm{mmMAGIC}}(s) &= 20\log_{10}\Bigg(\Bigg| 1 - \prod_{m=1}^{2}\sum_{n=1}^2 g_{mn}\\
&\times\left[ 0.5 - \frac{ph_{mn}}{Ph}F_{mn} \right] \Bigg| \Bigg)
\end{align}
where $g$ is equal to 1 in non-line-of-sight (NLoS) states, and is $\mathrm{sgn}( D1_{2n} + D2_{2n} - D1_{2k} - D2_{2k}  )$ otherwise, with $k=\mod({n,2}) + 1$, and 
\begin{align}
F_{mn} &= \cos(\varphi_{mn}) 
\left[
\frac{1}{2} - \frac{1}{\pi} \tan^{-1}\left( \frac{\pi V_{mn}}{2} \right)
\right] \\
ph_{mn} &= \exp\left(
- j \frac{2\pi}{\lambda} (D1_{mn} + D2_{mn})
\right) \\
Ph &= \exp\left(
- j \frac{2\pi}{\lambda} r
\right) \\
V_{2n} &= \sqrt{
\frac{\pi}{\lambda}
\left(
D1_{mn} + D2_{mn} - r_m
\right)
}
\end{align}
Fig. \ref{fig:mmMAGIC} presents a schematic drawing of the mmMAGIC model while showing the model's parameters. 

\section{Model vs. Measurements Comparison}
Fig. \ref{fig:model_measurements} presents ten measured human-blockage realizations reported in~\cite{Doeker2025HumanMotion} that are compared with the proposed model. As can be seen from the figures, the lower and upper bounds largely encompass the measurement results, with the outliers likely due to the arm motion of the blocking human, which creates additional shadowing not accounted by the model. Since the specific realization of the proposed model is stochastic, it should not be compared directly with the measurements. However, when observed over the entirety of the blockage event, the model shows similar first and second order statistics compared to the measurements.

\bibliographystyle{ieeetr}
\bibliography{biblio}

\end{document}